\documentclass[10pt,twocolumn,letterpaper]{article}

\usepackage[pagenumbers]{cvpr} 
\usepackage{multirow}
\usepackage{pifont}
\usepackage{booktabs}

\usepackage{graphicx}

\definecolor{cvprblue}{rgb}{0.21,0.49,0.74}
\usepackage[pagebackref,breaklinks,colorlinks,allcolors=cvprblue]{hyperref}

\def\confName{CVPR}
\def\confYear{2027}

\title{CelVec: Generating Vector Illustrations with Coupled Strokes and Regions}

\author{
    Xingyue Lin, Shuai Peng, Linchuan Gan, Jin Jiang, 
    Liangcai Gao\thanks{*Corresponding author} 
    \\
    Wangxuan Institute of Computer Technology, Peking University, Beijing, China \\
    {\tt\small linxingyue23@stu.pku.edu.cn, pengshuaipku@pku.edu.cn,}\\ {\tt\small lastprismer@stu.pku.edu.cn, jiangjin@stu.pku.edu.cn, gaoliangcai@pku.edu.cn}
}

\begin{document}
\maketitle


\begin{abstract}
Vector graphics generation aims to create scalable and editable graphics from text descriptions or reference images. In many illustrations, strokes define contours and details, while flat color regions convey shape and color. Despite these distinct roles, existing methods often represent both using filled shapes, matching the target appearance but failing to preserve coherent strokes and complete color regions for editing. To address this limitation, we present CelVec, a vector generation framework built on a Coupled Line--Color Graph (CLCG). CLCG connects strokes and filled regions through three geometric relationships: contour sharing, endpoint binding, and region containment. CelVec constructs the graph from coarse to fine and jointly optimizes strokes and filled regions through differentiable rendering while preserving their geometric relationships. Experiments on simple graphics and complex illustrations demonstrate that CelVec produces visually faithful results with compact vector structures and supports region recoloring, stroke restyling, and coupled stroke--region deformation.
\end{abstract}


\section{Introduction}
\label{sec:introduction}

\begin{figure}[t]
    \centering
    \includegraphics[width=\columnwidth]{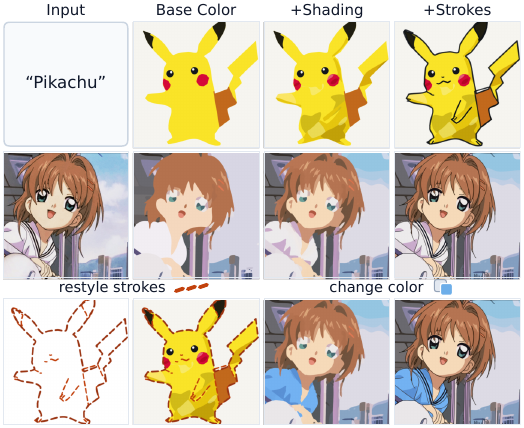}
    \vspace{-5pt}
    \caption{\textbf{Vector generation and editing with CelVec.}
    Given a text prompt or a raster illustration, CelVec constructs base color regions, local shading, and smooth strokes, demonstrating strong editability.}
    \label{fig:teaser}
    \vspace{-6pt}
\end{figure}

Vector graphics provide a scalable and editable representation of visual content, widely used in illustrations and design.~\cite{ferraiolo2000scalable}.
Recent advances in vector generation have enabled the automatic creation of such graphics from text descriptions or reference images~\cite{wu2023iconshop,jain2023vectorfusion,xing2024svgdreamer,ma2022towards, wang2025layered}.

Despite promising results on simple icons and symbols, generating vector illustrations that combine crisp linework with flat color regions remains challenging. 
This combination is common in animation, comics, and character design. 
Inspired by traditional cel animation, we refer to illustrations with lines and color regions as \emph{cel-style illustrations}. 
To reproduce this appearance, existing text-to-vector~\cite{jain2023vectorfusion, xing2024svgdreamer, polaczek2025neuralsvg} and image-to-vector~\cite{ma2022towards, wang2025layered} methods often use filled shapes to approximate both lines and color regions, without explicitly modeling strokes or their relationships with color regions.
Visible lines may therefore consist of thin filled shapes or disconnected fragments, while color regions may be broken into local patches.
Although the rendered results can resemble the intended appearance, their underlying primitives do not necessarily correspond to coherent strokes and complete color regions.
This mismatch limits structural quality and makes editing difficult.

\begin{figure}[t]
    \centering
    \includegraphics[width=0.9\columnwidth]{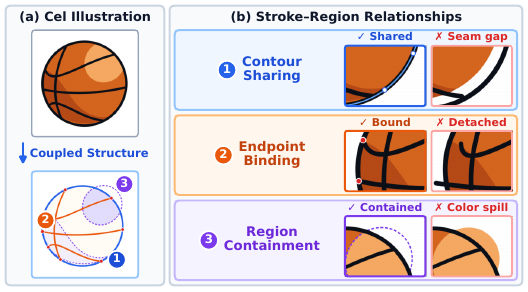}
    \caption{\textbf{Stroke--region relationships.}
    \textbf{(a)} A basketball decomposed into a shared contour, detail strokes, and contained highlight and shadow regions.
    \textbf{(b)} Without coupling, strokes and regions suffer from seam gaps, detached endpoints, or color spill.}
    \label{fig:intro_rel}
    \vspace{-10pt}
\end{figure}

As a result, generating cel-style vector illustrations requires modeling both strokes and filled regions. These elements are often connected through geometric relationships. For example, contour strokes share boundaries with filled regions, detail strokes may connect to contours, and local color regions lie within larger shapes, as shown in ~\Cref{fig:intro_rel}. 
A key challenge is therefore to infer these relationships and establish them in the vector representation during generation.

To address the challenge, we propose \textbf{CelVec}, a framework for generating cel-style vector illustrations through stroke--region coupling (\Cref{fig:teaser}).
At its core is the \textbf{Coupled Line--Color Graph (CLCG)}, a unified representation that decouples underlying curve geometry from stroke and region appearance attributes.
CLCG links strokes and filled regions through three geometric relationships: \emph{contour sharing} keeps outlines aligned with region boundaries, \emph{endpoint binding} prevents connected detail strokes from detaching at junctions, and \emph{region containment} confines local shading and color accents within their parent shapes.

Given a text prompt or a raster image, CelVec first extracts unified stroke and color cues and then operates in two stages.
The first stage constructs CLCG from coarse to fine, progressing from primary color shapes and outlines to interior detail strokes and local shading regions.
The second stage jointly optimizes curve geometry and appearance through differentiable rendering while preserving all geometric relationships in the graph.

To validate the effectiveness of CelVec, we conduct extensive experiments spanning simple graphics and complex illustrations.
For text-to-vector and image-to-vector tasks, CelVec improves text--image alignment and reconstructs complex illustrations more faithfully. 
It also produces more compact vector structures with stroke and region layers that are easier to edit.
Ablation studies show that our proposed relationship-preserving optimization reduces seam gaps, detached stroke endpoints, and color spill during refinement.

To summarize, our contributions are as follows:
\begin{itemize}
    \item We introduce CelVec, a method that couples explicit strokes and filled regions to generate cel-style vector illustrations with clean, editable structures.
    \item We propose CLCG to encode contour sharing, endpoint binding, and region containment, together with a framework for coarse-to-fine graph construction and relationship-preserving joint optimization.
    \item Compared with previous methods, CelVec achieves higher visual fidelity, more compact vector structures, and better stroke–region alignment during editing.
\end{itemize}
    
\section{Related Work}
\label{sec:related}

\subsection{Vector Graphics Generation}

Vector graphics generation aims to produce structured vector representations from text descriptions or raster images.
Existing methods can be broadly categorized into learning-based and optimization-based approaches.
Learning-based methods generate SVG sequences using autoregressive models~\cite{wu2023iconshop,tang2024strokenuwa,chen2025svgbuilder} or latent diffusion~\cite{arar2025swiftsketch, thamizharasan2024vecfusion}.
Recent approaches adapt language and vision--language models to SVG synthesis~\cite{xing2025empowering,rodriguez2025starvector,yang2025omnisvg,wang2026internsvg, wu2025chat2svg}.
Further developments incorporate rendering feedback~\cite{wang2026introsvg} and internal visual guidance~\cite{zhang2026duetsvg} to improve the generated results.
However, these methods may struggle to generate complex graphics outside their training distribution, leading to missing details or incomplete structures.

Optimization-based methods refine vector geometry and appearance through differentiable rasterization~\cite{li2020differentiable}.
They can leverage pretrained image models without training a dedicated vector generator, but require iterative optimization for each input.
For text-driven generation, VectorFusion~\cite{jain2023vectorfusion} transfers diffusion priors to vector graphics through score distillation.
SVGDreamer~\cite{xing2024svgdreamer} combines semantic decomposition with particle-based score distillation to improve editability and diversity.
SVGDreamer++~\cite{xing2025svgdreamer++} further introduces object- and part-level hierarchical vectorization and adaptive primitive control.
Other methods focus on the geometry and organization of generated paths.
Text-to-Vector~\cite{zhang2024text} optimizes a learned path representation and applies layer-wise refinement to improve geometric regularity.
NeuralSVG~\cite{polaczek2025neuralsvg} encodes layered shapes through an implicit neural network and uses ordered dropout to encourage meaningful shape organization.

For image-conditioned generation, vectorization methods seek to reconstruct raster appearance while recovering manageable vector structures.
LIVE~\cite{ma2022towards} progressively adds closed paths through component-wise initialization and layer-wise optimization.
LayerVec~\cite{wang2025layered} uses progressively simplified images to guide reconstruction from coarse semantic structures to finer details.
COVec~\cite{lin2026clair} separates albedo and illumination into editable vector layers.
These approaches improve reconstruction quality and the organization of filled shapes.

These methods for generating vector graphics from text or images primarily use filled regions to represent visual content.
However, these representations approximate visible lines with filled shapes, rather than explicit stroke primitives as desired in cel-style illustrations.
CelVec jointly constructs strokes and filled regions and couples their geometry to preserve this stroke--region structure.

\subsection{Stroke--Region Relationships}

Prior work has studied the organization and relationships of strokes and regions in vector graphics and drawing interpretation.
Vector Graphics Complexes~\cite{dalstein2014vgc} encode shared geometry and incidence among vertices, edges, and faces to support consistent editing.
StrokeAggregator~\cite{liu2018strokeaggregator}, StrokeStrip~\cite{pagurek2021strokestrip}, and StripMaker~\cite{liu2023stripmaker} consolidate groups of strokes into coherent curve representations.
Beyond individual curves, other methods infer intended stroke connectivity~\cite{yin2022sketchconnectivity} or identify fillable regions in drawings with gaps~\cite{scrivener2024winding}.
Closure-aware sketch simplification~\cite{liu2015closure} jointly considers stroke grouping and region interpretation.
Nguyen et al.~\cite{nguyen2024region} jointly simplify lines and regions in drawings extracted from 3D models.
By considering line removal and region merging together, their method preserves region closure and supports consistent line--region stylization.

These approaches focus on representing, interpreting, or simplifying existing graphics, rather than constructing coupled strokes and filled regions for vector generation.
CelVec automatically establishes stroke--region relationships during graph construction and preserves them throughout differentiable optimization of geometry and appearance.


\section{Coupled Line--Color Graph}
\label{sec:clcg}

Cel-style illustrations combine explicit contour and detail strokes with primary and local filled regions: contour strokes follow selected region boundaries, detail strokes connect to or lie inside contours, and local regions for shading and accents sit within primary regions.
To represent these primitives and their geometric couplings in a unified form, we model an illustration as a Coupled Line--Color Graph:
\begin{equation}
    \mathcal{G} =
    \bigl(\mathcal{C},\, \mathcal{R},\, \mathcal{S},\, \mathcal{E}\bigr),
    \label{eq:clcg_def}
\end{equation}
where $\mathcal{C}$, $\mathcal{R}$, $\mathcal{S}$, and $\mathcal{E}$
denote the underlying curves, filled regions, strokes, and geometric relationships, respectively.

Unlike conventional representations where each path bundles its own geometry with style attributes, CLCG decouples underlying curves from visual appearance.
Each curve $C \in \mathcal{C}$ is an open or closed piecewise cubic B\'ezier curve parameterized by control points.
Filled regions and strokes form graphic primitives by attaching appearance attributes to curves in $\mathcal{C}$:
\begin{equation}
    R = (B_R,\, c,\, \tau), \qquad
    S = (C,\, w,\, c,\, \tau),
    \label{eq:primitive_def}
\end{equation}
where $c$, $\tau$, and $w$ denote color, opacity, and stroke width, and $S$ references an open or closed curve $C \in \mathcal{C}$.
Here, $B_R = \bigl((C_1, \sigma_1), \dots, (C_m, \sigma_m)\bigr)$ is an ordered cycle of oriented boundary curves with $C_k \in \mathcal{C}$ and traversal sign $\sigma_k \in \{+1, -1\}$, where $\sigma_k = -1$ reverses the control-point order of $C_k$.
Consecutive oriented curves share junction endpoints end to end to form a single closed boundary. A boundary can consist of one closed curve or several connected curves, and adjacent regions may reference a common boundary curve with opposite traversal signs.
Because each $C_k$ can be referenced by a stroke independently, a region may carry contour strokes along its entire boundary, along selected boundary curves, or not at all.

\begin{figure}[t]
    \centering
    \includegraphics[width=0.95\columnwidth]{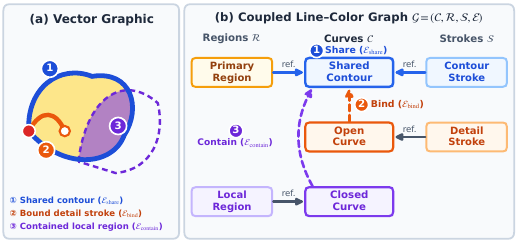}
    \vspace{-4pt}
    \caption{\textbf{CLCG representation.}
    \textbf{(a)} A vector illustration with a shared contour, a bound detail stroke, and a contained local region.
    \textbf{(b)} Regions $\mathcal{R}$ and strokes $\mathcal{S}$ reference curves in $\mathcal{C}$ and are coupled through three geometric relationships.}
    \label{fig:clcg_structure}
    \vspace{-5pt}
\end{figure}

As illustrated in \Cref{fig:clcg_structure}, we define three types of geometric relationships in
$\mathcal{E} =
(\mathcal{E}_{\mathrm{share}},
 \mathcal{E}_{\mathrm{bind}},
 \mathcal{E}_{\mathrm{contain}})$:

\begin{itemize}
    \item \textbf{Contour sharing $\mathcal{E}_{\mathrm{share}}$:}
    When a contour stroke $S \in \mathcal{S}$ follows a boundary curve $C_k$ of a region $R \in \mathcal{R}$, both reference the same curve $C_k \in \mathcal{C}$ as a shared contour.
    Deforming $C_k$ updates the contour stroke and the incident region boundary together while keeping their appearance attributes independent.

    \item \textbf{Endpoint binding $\mathcal{E}_{\mathrm{bind}}$:}
    A detail stroke $S \in \mathcal{S}$ references its own open curve in $\mathcal{C}$.
    When an endpoint of this curve meets a shared contour $C$, we anchor the endpoint to its contact point on $C$ so that they remain connected during deformation, while unattached endpoints stay free.

    \item \textbf{Region containment $\mathcal{E}_{\mathrm{contain}}$:}
    A local region $R_{\mathrm{loc}} \in \mathcal{R}$ for interior shadows, highlights, or color accents is paired with a parent primary region $R_{\mathrm{par}} \in \mathcal{R}$ through rendered containment.
    Rather than constraining the closed boundary curve of $R_{\mathrm{loc}}$ to lie strictly inside $R_{\mathrm{par}}$, only its portion within $R_{\mathrm{par}}$ is rendered---exported via SVG \texttt{<clipPath>}---preventing color spill without requiring outlines along smooth shading transitions.
\end{itemize}

Together, these relationships organize an illustration into a clear structural hierarchy: primary regions and contour strokes on shared contours define the primary structure, while bound detail strokes and contained local regions add interior stroke and color details.

\begin{figure*}[t]
    \centering
    \includegraphics[width=\textwidth]{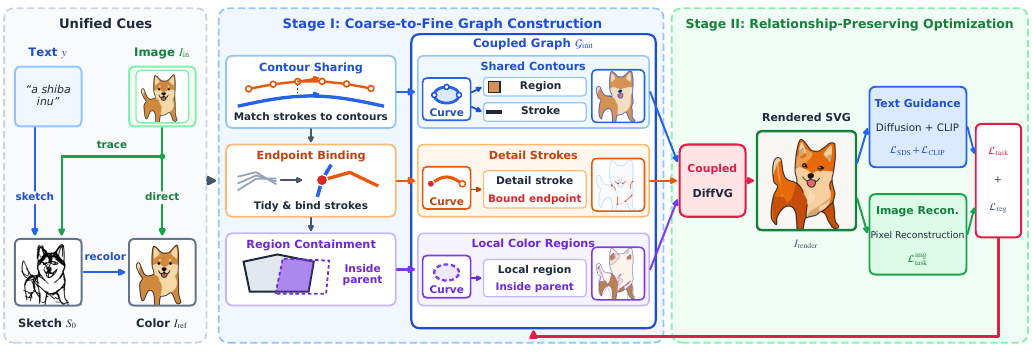}
    \vspace{-4pt}
    \caption{\textbf{Overview of CelVec.}
    For text input, the prompt $y$ produces initial strokes $S_0$ that condition the color reference $I_{\mathrm{ref}}$; for image input, $I_{\mathrm{in}}$ directly serves as $I_{\mathrm{ref}}$ while its line art is traced into $S_0$.
    \textbf{Stage~I} constructs the Coupled Line--Color Graph $\mathcal{G}_{\mathrm{init}}$ from coarse to fine via contour sharing, endpoint binding, and region containment.
    \textbf{Stage~II} jointly refines curve geometry and appearance through relationship-preserving differentiable rendering under text guidance or image reconstruction.}
    \label{fig:method_overview}
    \vspace{-5pt}
\end{figure*}

\section{Method}
\label{sec:method}

Given either a text prompt $y$ or an input image $I_{\mathrm{in}}$, CelVec generates an editable vector illustration by constructing and optimizing a Coupled Line--Color Graph.
As shown in \Cref{fig:method_overview}, we first convert the input into initial strokes $S_0$ and a color reference $I_{\mathrm{ref}}$ so that both input modalities share the same intermediate cues.
\textbf{Stage~I} relates $S_0$ and $I_{\mathrm{ref}}$ from coarse to fine to build $\mathcal{G}_{\mathrm{init}}$, and \textbf{Stage~II} jointly refines geometry and appearance through differentiable rendering before exporting the optimized SVG.

\subsection{Unified Stroke and Color Cues}
\label{sec:cues}

Constructing CLCG requires both stroke cues for outlines and details and color cues for regions, neither of which is directly provided in vector form by text prompts or raster images.
We therefore map either input onto the same intermediate pair $(S_0, I_{\mathrm{ref}})$:
\begin{itemize}
    \item \textbf{Text input:}
    Given a text prompt $y$, we generate initial strokes $S_0$ with a text-to-sketch model and synthesize a sketch-conditioned color reference $I_{\mathrm{ref}}$ whose color layout aligns with $S_0$.
    \item \textbf{Image input:}
    Given an input image $I_{\mathrm{in}}$, we directly set $I_{\mathrm{ref}} = I_{\mathrm{in}}$ and trace visible line art from $I_{\mathrm{in}}$ into initial strokes $S_0$.
\end{itemize}
Once $(S_0, I_{\mathrm{ref}})$ is obtained, text-to-vector and image-to-vector generation share the same graph construction and optimization pipeline.

\subsection{Coarse-to-Fine Graph Construction}
\label{sec:stage1}

Stage~I constructs $\mathcal{G}_{\mathrm{init}}$ from $(S_0, I_{\mathrm{ref}})$ by fitting region boundaries and stroke paths as piecewise cubic B\'ezier curves in $\mathcal{C}$.
Proceeding from coarse to fine, we first establish primary regions and shared contours, next consolidate detail strokes with endpoint bindings, and finally introduce contained local regions to obtain $\mathcal{G}_{\mathrm{init}}$.

\noindent\textbf{Primary regions and shared contours.}
We smooth out dark line pixels in $I_{\mathrm{ref}}$ and segment the image
by color from coarse to fine to extract primary regions
$R_{\mathrm{par}} \in \mathcal{R}$. For text-generated references, $S_0$
also helps localize the foreground. We first split region boundaries
at multi-region junctions to obtain candidate curves $C \in \mathcal{C}$.

\begin{figure}[t]
    \centering
    \includegraphics[width=0.95\columnwidth]{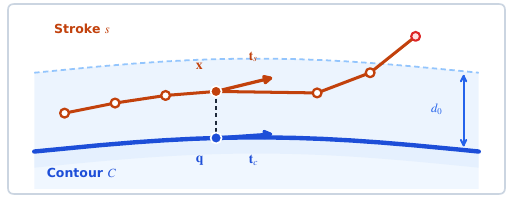}
    \vspace{-4pt}
    \caption{\textbf{Stroke--contour matching.} A stroke point $\mathbf{x} \in s$ matches its nearest contour point $\mathbf{q} \in C$ when $\|\mathbf{x}-\mathbf{q}\| \le d_0$ and their unit tangents $\mathbf{t}_s, \mathbf{t}_c$ align within $\theta_0$.}
    \label{fig:line_region_matching}
    \vspace{-5pt}
\end{figure}

The initial strokes in $S_0$ help identify which candidate curves
correspond to salient outlines. For a stroke $s \in S_0$ with sampled
points $\mathcal{X}_s$, we measure its alignment with $C$ by proximity
and tangent consistency (\Cref{fig:line_region_matching}) as
\begin{equation}
    r(s,C)=\frac{1}{|\mathcal{X}_s|}\sum_{\mathbf{x}\in \mathcal{X}_s}
    \mathbf{1}\!\left[\|\mathbf{x}-\mathbf{q}\|\leq d_0\right]
    \mathbf{1}\!\left[|\mathbf{t}_{s}^{\mathsf T}\mathbf{t}_{c}|\geq\cos\theta_0\right],
    \label{eq:line_region_match}
\end{equation}
where $\mathbf{1}[\cdot]$ is the indicator function, $\mathbf{q}$ is the
nearest point on $C$ to $\mathbf{x}$, $\mathbf{t}_{s}$ and $\mathbf{t}_{c}$
are the unit tangents at $\mathbf{x}$ and $\mathbf{q}$, and $d_0$ and
$\theta_0$ are the distance and angle thresholds.

For pairs that meet the matching threshold, we project samples that pass
both tests onto $C$ to identify covered intervals. We then split the
boundary at the interval endpoints to form the ordered cycle $B_R$.
For each sufficiently covered segment, we add a contour stroke that
references the same curve as the region boundary and record the sharing
in $\mathcal{E}_{\mathrm{share}}$.

\noindent\textbf{Detail strokes and endpoint binding.}
Since shared contours already carry contour strokes, we remove the matched portions of $S_0$ and retain the unmatched stroke fragments for interior details.
Nearby fragments with similar directions are merged into smooth detail strokes in $\mathcal{S}$.
When an endpoint of a detail stroke lies near a shared contour $C$, we bind it to its contact point on $C$ and record the connection in $\mathcal{E}_{\mathrm{bind}}$, while unattached endpoints remain free.

\noindent\textbf{Local regions and containment.}
Beyond primary regions and strokes, cel illustrations rely on interior shadows, highlights, and color accents.
To introduce these finer variations without splitting primary regions, we create local regions $R_{\mathrm{loc}} \in \mathcal{R}$ paired with parent primary regions $R_{\mathrm{par}} \in \mathcal{R}$ in $\mathcal{E}_{\mathrm{contain}}$.
When $I_{\mathrm{ref}}$ exhibits distinct color variations inside $R_{\mathrm{par}}$, we extract them directly as local regions; when $I_{\mathrm{ref}}$ provides mostly flat fills, we initialize highlight and shadow local regions near the boundaries of large primary regions for Stage~II to refine.
Combining the primary regions, shared contours, detail strokes, and local regions yields the initialized graph $\mathcal{G}_{\mathrm{init}}$.

\subsection{Relationship-Preserving Optimization}
\label{sec:stage2}

Starting from $\mathcal{G}_{\mathrm{init}}$, Stage~II jointly optimizes curve control points in $\mathcal{C}$, region colors in $\mathcal{R}$, and stroke widths and colors in $\mathcal{S}$.
At each iteration, we render $\mathcal{G}$ into an image $I_{\mathrm{render}}$ via a differentiable rasterizer~\cite{li2020differentiable}.
To preserve the three geometric relationships encoded in CLCG during optimization, we introduce three corresponding modules: coupled updates on shared contours, coherent deformation of bound strokes, and differentiable region containment.

\noindent\textbf{Coupled updates on shared contours.}
When rendering a region $R \in \mathcal{R}$, we concatenate the control points of its oriented boundary cycle $B_R$ in order (reversing curves with $\sigma_k = -1$) into a closed path for color filling, while each contour stroke $S \in \mathcal{S}$ in $\mathcal{E}_{\mathrm{share}}$ is drawn along its referenced shared contour $C_k$.
During backpropagation, gradients from incident regions and the contour stroke accumulate on the same control points of $C_k$, while shared junction endpoints are tied together (with collinear tangent handles at smooth degree-2 joins) so partitioned boundaries remain watertight.

\noindent\textbf{Coherent deformation of bound strokes.}
As shared contours deform, detail strokes connected via $\mathcal{E}_{\mathrm{bind}}$ should stay attached without inheriting high-frequency boundary bends.
For a detail stroke curve with initial endpoints $\mathbf{a}_0,\mathbf{b}_0$ and updated endpoint positions $\mathbf{a},\mathbf{b}$ on its bound contours, we map each initial control point $\mathbf{p}_i^0$ through the chord similarity transform $T$:
\begin{equation}
    T(\mathbf{p})=\mathbf{a}+s\mathbf{R}(\mathbf{p}-\mathbf{a}_0),
    \qquad
    \tilde{\mathbf{p}}_i=T(\mathbf{p}_i^0)+\eta_i(\mathbf{p}_i-\mathbf{p}_i^0),
    \label{eq:follower}
\end{equation}
where $\mathbf{p}_i$ is the learnable control point, $\mathbf{R}$ and $s=\|\mathbf{b}-\mathbf{a}\|/\|\mathbf{b}_0-\mathbf{a}_0\|$ denote the rotation and uniform scale between the initial and updated endpoint chords.
We set $\eta_i=0$ at bound endpoints to maintain exact attachment and use a small value at interior control points for gentle curve refinement; a singly bound curve uses its learnable free endpoint as the second chord end.
The rasterizer uses $\tilde{\mathbf{p}}_i$ to draw the stroke so that
it stays attached and retains its overall shape as the contour deforms.

\noindent\textbf{Differentiable region containment.}
For each pair $(R_{\mathrm{loc}}, R_{\mathrm{par}}) \in \mathcal{E}_{\mathrm{contain}}$, rendered containment displays only the portion of $R_{\mathrm{loc}}$ inside $R_{\mathrm{par}}$ in $I_{\mathrm{render}}$, without constraining the boundary curve of $R_{\mathrm{loc}}$ to remain geometrically inside $R_{\mathrm{par}}$.
Since hard clipping is non-differentiable, we rasterize $R_{\mathrm{loc}}$ into an alpha map $A$ and color image $I_{\mathrm{loc}}$, rasterize $R_{\mathrm{par}}$ into a soft coverage mask $M_{\mathrm{par}} \in [0,1]$, and mask the local contribution via
\begin{equation}
    \widetilde{A}=A\, M_{\mathrm{par}}, \qquad
    \widetilde{I}_{\mathrm{loc}}=I_{\mathrm{loc}}\, M_{\mathrm{par}}.
    \label{eq:diff_clip}
\end{equation}
Because $(A, I_{\mathrm{loc}})$ and $M_{\mathrm{par}}$ depend differentiably on the boundary curves of $R_{\mathrm{loc}}$ and $R_{\mathrm{par}}$, gradients flow to both curves while matching SVG \texttt{<clipPath>} behavior at export.

\noindent\textbf{Optimization objective.}
Let $\theta$ collect the optimizable geometry and appearance parameters of $\mathcal{G}$.
We optimize $\theta$ by minimizing a task loss together with curve regularization:
\begin{equation}
    \mathcal{L} = \mathcal{L}_{\mathrm{task}}
    + \lambda_{\mathrm{reg}}\mathcal{L}_{\mathrm{reg}}(\mathcal{G}),
    \label{eq:total_loss}
\end{equation}
where $\mathcal{L}_{\mathrm{reg}}(\mathcal{G})$ encourages curve smoothness and prevents excessive drift from $\mathcal{G}_{\mathrm{init}}$.
For text-conditioned generation from prompt $y$, $\mathcal{L}_{\mathrm{task}}$ combines Score Distillation Sampling~\cite{poole2023dreamfusion,jain2023vectorfusion} from a pretrained diffusion model~\cite{rombach2022high} with CLIP~\cite{radford2021learning} alignment:
\begin{equation}
    \mathcal{L}_{\mathrm{task}}^{\mathrm{text}}
    = \lambda_{\mathrm{SDS}}\mathcal{L}_{\mathrm{SDS}}(I_{\mathrm{render}},y)
    + \lambda_{\mathrm{CLIP}}\mathcal{L}_{\mathrm{CLIP}}(I_{\mathrm{render}},y).
    \label{eq:sds_grad}
\end{equation}
For image-conditioned vectorization of $I_{\mathrm{in}}$, we minimize the image reconstruction error between the rendered graphic and the input image:
\begin{equation}
    \mathcal{L}_{\mathrm{task}}^{\mathrm{img}}
    = \|I_{\mathrm{render}} - I_{\mathrm{in}}\|_2^2.
    \label{eq:img_loss}
\end{equation}
    
\section{Experiments}
\label{sec:experiments}

\subsection{Experimental Setup}
\label{sec:exp_setup}

\begin{figure*}[t]
    \centering
    \includegraphics[width=\textwidth]{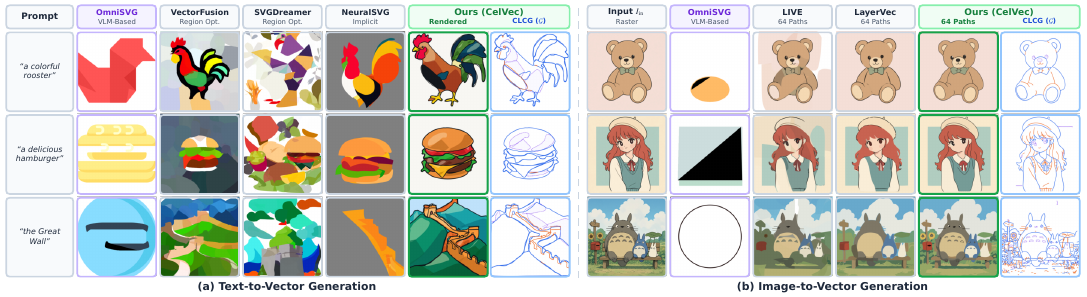}
    \vspace{-7pt}
    \caption{\textbf{Qualitative comparison on (a) text-to-vector and (b) image-to-vector generation.} For CelVec, we show the rendered graphic (at $64$ paths in \textbf{(b)}) alongside the coupled graph $\mathcal{G}$ (uncapped in \textbf{(b)}), where solid blue, solid orange, and dashed purple curves denote shared contours, detail strokes, and contained local regions.}
    \label{fig:qual_comp}
    \vspace{-9pt}
\end{figure*}

\noindent\textbf{Implementation details.}
We implement CelVec in PyTorch with DiffVG~\cite{li2020differentiable} on NVIDIA L40S GPUs.
For text inputs, DiffSketcher~\cite{xing2023diffsketcher} generates $S_0$, Qwen-Image-Edit~\cite{qwenteam2025imageedit} produces $I_{\mathrm{ref}}$, and Stable Diffusion v1.5~\cite{rombach2022high} with CLIP ViT-B/32~\cite{radford2021learning} guides Stage~II.
For image inputs, we set $I_{\mathrm{ref}} = I_{\mathrm{in}}$, trace visible line art for $S_0$, and optimize Stage~II under \Cref{eq:img_loss}. 
We use Adam optimizer~\cite{kingma2014adam} for optimization in both tasks. Additional details are provided in the supplementary material.

\noindent\textbf{Benchmarks.}
For text-to-vector, we use 128 VectorFusion~\cite{jain2023vectorfusion} prompts. 
We divide the 128 prompts into two groups: 52 simple single-object prompts and 76 complex multi-object or scene prompts.
For image-to-vector, we build a $512 \times 512$ benchmark of 128 cel images synthesized with FLUX.1-schnell~\cite{labs2024flux} from curated prompts, split into 64 simple isolated subjects and 64 complex character, architecture, and scene illustrations.

\noindent\textbf{Evaluation metrics.}
All SVGs are rendered at $512 \times 512$.
We report CLIP ViT-L/14~\cite{radford2021learning} and SigLIP~\cite{zhai2023sigmoid} similarities ($\times 100$) for text-to-vector, and SSIM~\cite{wang2004image} and LPIPS~\cite{zhang2018unreasonable} for image-to-vector. For structural compactness, we report path count and self-intersecting curve rate (Self-Int.).

\noindent\textbf{Baselines.}
For text-to-vector, we compare with VLM-based OmniSVG~\cite{yang2025omnisvg}, IntroSVG~\cite{wang2026introsvg}, and InternSVG~\cite{wang2026internsvg}, and optimization-based VectorFusion~\cite{jain2023vectorfusion}, SVGDreamer~\cite{xing2024svgdreamer}, and NeuralSVG~\cite{polaczek2025neuralsvg}.
For image-to-vector, we compare with unbounded VTracer~\cite{vtracer}, VLM-based OmniSVG~\cite{yang2025omnisvg} and InternSVG~\cite{wang2026internsvg}, and optimization-based LIVE~\cite{ma2022towards} and LayerVec~\cite{wang2025layered}.

\subsection{Main Results}
\label{sec:main_results}

\noindent\textbf{Text-to-Vector Generation.}
\Cref{fig:qual_comp}a compares CelVec with text-to-vector baselines across diverse prompts.
VLM-based generators (represented by OmniSVG) output filled paths without stroke primitives and often collapse into coarse geometric shapes on complex scenes.
VectorFusion and SVGDreamer stack overlapping filled paths to mimic lines and shading, fragmenting parts and blurring details such as the rooster's feathers, the hamburger's layers, and the Great Wall's watchtowers, while NeuralSVG misses background context and detail strokes.
CelVec synthesizes crisp strokes coupled with coherent color regions and clean underlying structure.

\begin{table}[t]
\caption{\textbf{Quantitative comparison on text-to-vector generation across simple and complex prompts.} }
\label{tab:quant_align}
\centering
\footnotesize
\setlength{\tabcolsep}{2.6pt}
\renewcommand{\arraystretch}{0.88}
\resizebox{\columnwidth}{!}{%
\begin{tabular}{llcccccc}
\toprule
 & & \multicolumn{2}{c}{\textbf{Simple}} & \multicolumn{2}{c}{\textbf{Complex}} & \multicolumn{2}{c}{\textbf{Structure}} \\
\cmidrule(lr){3-4}\cmidrule(lr){5-6}\cmidrule(lr){7-8}
\textbf{Budget} & \textbf{Method} & \textbf{CLIP$\uparrow$} & \textbf{SigLIP$\uparrow$} & \textbf{CLIP$\uparrow$} & \textbf{SigLIP$\uparrow$} & \textbf{Paths$\downarrow$} & \textbf{Self-Int.$\downarrow$} \\
\midrule
\multirow{4}{*}{\shortstack[l]{Model\\det.}}
 & OmniSVG~\cite{yang2025omnisvg} & 17.20 & 5.01 & 13.12 & -0.09 & 20.3 & 7.12\% \\
 & IntroSVG~\cite{wang2026introsvg} & 17.79 & 6.67 & 13.31 & 0.51 & \textbf{9.8} & \underline{5.39\%} \\
 & InternSVG~\cite{wang2026internsvg} & 18.06 & 6.90 & 13.49 & 0.78 & \underline{13.9} & \textbf{2.85\%} \\
 & NeuralSVG~\cite{polaczek2025neuralsvg} & 22.01 & 11.52 & 20.45 & 9.50 & 16.0 & 16.80\% \\
\midrule
\multirow{4}{*}{$\le 16$}
 & VectorFusion~\cite{jain2023vectorfusion} & 20.06 & 9.47 & 18.21 & 6.14 & 16.0 & 11.47\% \\
 & SVGDreamer~\cite{xing2024svgdreamer} & 19.39 & 9.52 & 18.98 & 7.98 & 16.0 & 54.83\% \\
 & Ours, regions $\mathcal{R}$ & \textbf{22.84} & \underline{13.31} & \textbf{22.57} & \underline{13.09} & \textbf{9.2} & \textbf{0.00\%} \\
 & \textbf{CelVec} & \underline{22.22} & \textbf{13.46} & \underline{22.42} & \textbf{13.48} & \underline{15.6} & \underline{0.07\%} \\
\midrule
\multirow{4}{*}{$\le 32$}
 & VectorFusion~\cite{jain2023vectorfusion} & 21.88 & 11.33 & 21.96 & 9.62 & 32.0 & 14.65\% \\
 & SVGDreamer~\cite{xing2024svgdreamer} & 20.26 & 10.77 & 20.26 & 9.66 & 32.0 & 56.27\% \\
 & Ours, regions $\mathcal{R}$ & \underline{22.90} & \underline{13.63} & \underline{23.36} & \underline{14.03} & \textbf{16.5} & \underline{0.05\%} \\
 & \textbf{CelVec} & \textbf{23.09} & \textbf{13.87} & \textbf{23.83} & \textbf{14.66} & \underline{27.9} & \textbf{0.04\%} \\
\midrule
\multirow{4}{*}{$\le 64$}
 & VectorFusion~\cite{jain2023vectorfusion} & \textbf{23.31} & 12.98 & \underline{23.53} & 12.51 & 64.0 & 22.01\% \\
 & SVGDreamer~\cite{xing2024svgdreamer} & 20.54 & 12.10 & 21.67 & 12.02 & 64.0 & 57.98\% \\
 & Ours, regions $\mathcal{R}$ & 22.90 & \underline{13.64} & 23.13 & \underline{14.21} & \textbf{24.0} & \underline{0.03\%} \\
 & \textbf{CelVec} & \underline{23.09} & \textbf{13.96} & \textbf{24.11} & \textbf{15.13} & \underline{41.5} & \textbf{0.03\%} \\
\bottomrule
\end{tabular}%
}
\end{table}

\Cref{tab:quant_align} reports quantitative results across simple and complex prompts alongside SVG structural metrics under model-determined and budgeted path counts.
VLM-based generators degrade sharply from simple objects to complex scenes, where SigLIP scores drop near zero.
Across all path budgets, CelVec achieves the best SigLIP similarity, with especially clear gains on complex prompts and tight budgets such as $16$ and $32$ paths.
Even our standalone region layer $\mathcal{R}$ surpasses region-only optimization baselines, and coupling explicit strokes in CelVec consistently improves semantic alignment further.

\begin{table}[t]
\caption{\textbf{Quantitative comparison on image-to-vector generation across simple and complex illustrations.}}
\label{tab:img2vec}
\centering
\footnotesize
\setlength{\tabcolsep}{2.4pt}
\renewcommand{\arraystretch}{0.88}
\resizebox{\columnwidth}{!}{%
\begin{tabular}{llcccccc}
\toprule
 & & \multicolumn{2}{c}{\textbf{Simple}} & \multicolumn{2}{c}{\textbf{Complex}} & \multicolumn{2}{c}{\textbf{Structure}} \\
\cmidrule(lr){3-4}\cmidrule(lr){5-6}\cmidrule(lr){7-8}
\textbf{Budget} & \textbf{Method} & \textbf{SSIM$\uparrow$} & \textbf{LPIPS$\downarrow$} & \textbf{SSIM$\uparrow$} & \textbf{LPIPS$\downarrow$} & \textbf{Paths$\downarrow$} & \textbf{Self-Int.$\downarrow$} \\
\midrule
\multirow{3}{*}{\shortstack[l]{Unbd./\\VLM}}
 & VTracer~\cite{vtracer} & 0.941 & 0.042 & 0.860 & 0.097 & 649.4 & \textbf{0.50\%} \\
 & OmniSVG~\cite{yang2025omnisvg} & 0.740 & 0.476 & 0.349 & 0.874 & 28.6 & 10.41\% \\
 & InternSVG~\cite{wang2026internsvg} & 0.742 & 0.444 & 0.469 & 0.813 & \textbf{23.3} & 8.71\% \\
\midrule
\multirow{3}{*}{$\le 32$}
 & LIVE~\cite{ma2022towards} & 0.869 & 0.163 & 0.597 & 0.497 & 32.0 & 39.45\% \\
 & LayerVec~\cite{wang2025layered} & \underline{0.878} & \underline{0.139} & \underline{0.624} & \underline{0.413} & 32.0 & \underline{17.26\%} \\
 & \textbf{CelVec} & \textbf{0.884} & \textbf{0.118} & \textbf{0.678} & \textbf{0.317} & \textbf{32.0} & \textbf{1.65\%} \\
\midrule
\multirow{3}{*}{$\le 64$}
 & LIVE~\cite{ma2022towards} & 0.898 & 0.114 & 0.650 & 0.400 & 64.0 & 56.91\% \\
 & LayerVec~\cite{wang2025layered} & \textbf{0.912} & \textbf{0.091} & \underline{0.655} & \underline{0.352} & 64.0 & \underline{18.82\%} \\
 & \textbf{CelVec} & \underline{0.901} & \underline{0.091} & \textbf{0.698} & \textbf{0.287} & \textbf{63.6} & \textbf{1.98\%} \\
\midrule
\multirow{3}{*}{$\le 128$}
 & LIVE~\cite{ma2022towards} & \underline{0.923} & 0.076 & \underline{0.706} & 0.311 & 128.0 & 72.98\% \\
 & LayerVec~\cite{wang2025layered} & \textbf{0.945} & \textbf{0.050} & 0.700 & \underline{0.287} & 128.0 & \underline{23.07\%} \\
 & \textbf{CelVec} & 0.912 & \underline{0.073} & \textbf{0.717} & \textbf{0.258} & \textbf{122.6} & \textbf{1.75\%} \\
\bottomrule
\end{tabular}%
}
\end{table}

\noindent\textbf{Image-to-Vector Generation.}
In \Cref{fig:qual_comp}b, OmniSVG reduces the inputs to simple geometric shapes.
LIVE and LayerVec recover the main forms and colors by fitting filled shapes that also approximate outlines and fine details.
The CLCG column shows how CelVec represents outlines and detail lines as explicit strokes.
Separating strokes from fills keeps the linework continuous and the color regions coherent, as seen in the facial features of the portrait and the sunflowers in the complex scene.

\Cref{tab:img2vec} compares image vectorization on 64 simple graphics and 64 complex illustrations.
VTracer achieves high reconstruction fidelity with a substantially larger path count.
The VLM-based OmniSVG and InternSVG use relatively few paths and achieve substantially lower reconstruction fidelity than CelVec, especially on complex illustrations.
At comparable path budgets, CelVec achieves higher reconstruction fidelity than LIVE and LayerVec in most settings and consistently yields fewer self-intersections.

\begin{figure}[t]
    \centering
    \includegraphics[width=0.9\columnwidth]{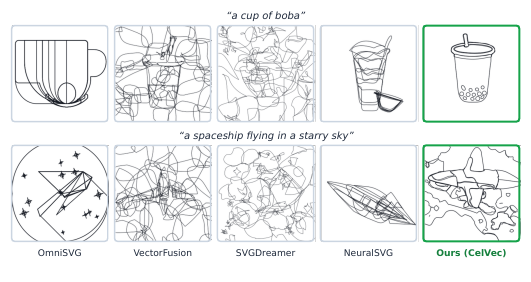}
    \vspace{-7pt}
    \caption{\textbf{Comparison of underlying curve structures on text-to-vector generation.}}
    \label{fig:wireframe_comp}
    \vspace{-6pt}
\end{figure}

\begin{figure}[t]
    \centering
    \includegraphics[width=0.95\columnwidth]{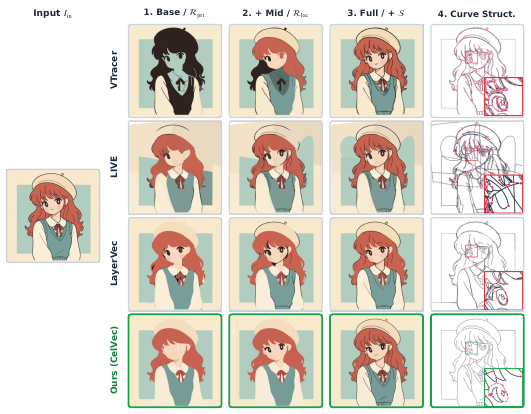}
    \vspace{-7pt}
    \caption{\textbf{Bottom-up layer construction and curve structures on image-to-vector generation.} 
    }
    \label{fig:img2vec_hierarchy}
    \vspace{-10pt}
\end{figure}

\noindent\textbf{Compact Structure.}
\Cref{fig:wireframe_comp} visualizes the underlying vector curves on text-to-vector generation without color fills.
OmniSVG reduces objects to coarse geometric primitives, VectorFusion and SVGDreamer scatter tangled loops across the canvas, and NeuralSVG stacks loosely aligned curves without clear part boundaries.
In contrast, CelVec organizes clean shared contours and detail strokes around semantic parts, clearly separating details such as the cup rim, straw, and pearls as well as the spaceship's wings and cockpit.

\Cref{fig:img2vec_hierarchy} further inspects image-to-vector results from the bottom up, showing how each method decomposes the target image into layered vector paths.
It is shown that VTracer~\cite{vtracer} stacks narrow boundary patches with dense anchors over a coarse dark silhouette.
LIVE~\cite{ma2022towards} stacks overlapping fills, and LayerVec~\cite{wang2025layered} uses uncoupled filled paths to approximate fine lines.
In contrast, CelVec uses primary color regions to capture overall shapes, local regions to capture finer color variations, and explicit strokes to fit the linework, yielding a clean layer hierarchy and a compact curve structure with sparse anchors.
Additionally, at matched path budgets, CelVec consistently yields lower self-intersection rates than the baselines across both tasks (\Cref{tab:quant_align,tab:img2vec}), showing more regular curve structures.

\begin{figure}[t]
    \centering
    \includegraphics[width=0.99\columnwidth]{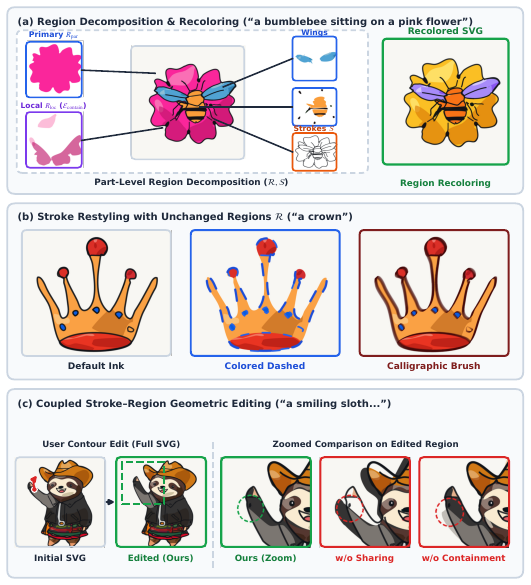}
    \vspace{-7pt}
    \caption{\textbf{Region, stroke, and coupled stroke--region editability.} 
    }
    \label{fig:struct_edit}
    \vspace{-10pt}

\end{figure}

\noindent\textbf{Vector Editability.}
\Cref{fig:struct_edit} demonstrates three editing workflows enabled by CLCG.
It can be seen how CLCG makes vector illustrations easier to edit by allowing independent changes to stroke and fill appearance while keeping their geometry aligned.
In \Cref{fig:struct_edit}a, separating primary and local color regions from strokes lets users recolor parts of the illustration, such as the flower and the bee's wings, while preserving the outlines.
In \Cref{fig:struct_edit}b, explicit stroke centerlines allow users to restyle the crown's linework as colored dashes or calligraphic brush strokes while preserving its fills.
In \Cref{fig:struct_edit}c, reshaping the sloth's raised paw moves the contour stroke and fill boundary together, carries bound detail strokes with the deformation, and keeps local shading inside the edited region.

\subsection{Ablation Study}
\label{sec:ablation}

\begin{figure}[t]
    \centering
    \includegraphics[width=0.93\columnwidth]{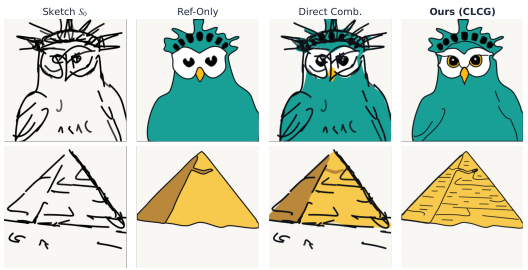}
    \caption{\textbf{Ablation on Stage~I graph construction.} 
    }
    \label{fig:ablation_constr}
\end{figure}

\noindent\textbf{Coarse-to-Fine Graph Construction.}
\Cref{fig:ablation_constr} compares Stage~I construction against reference-only outlining without $S_0$ and direct combination of raw $S_0$ with segmented primary regions.
Reference-only outlining misses interior detail strokes, while direct combination leaves duplicate strokes misaligned with region boundaries; matching and merging $S_0$ yields aligned shared contours and clean detail strokes.

\begin{figure}[t]
    \centering
    \includegraphics[width=\columnwidth]{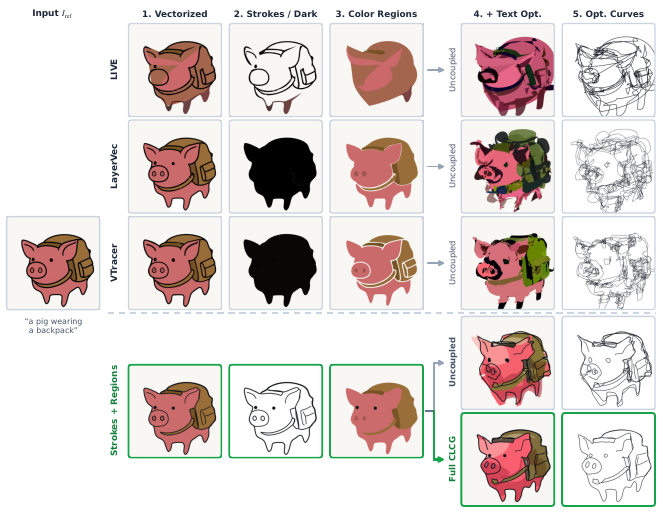}
    \caption{\textbf{Stage~I decomposition and Stage~II pure text-guided optimization on the same color reference $I_{\mathrm{ref}}$.} 
    }
    \label{fig:same_ref_pig}
\end{figure}

\noindent\textbf{Representation and Relationship-Preserving Optimization.}
As shown in \Cref{fig:same_ref_pig}, given the same color reference $I_{\mathrm{ref}}$, LIVE~\cite{ma2022towards} approximates dark lines with small filled shapes, while LayerVec~\cite{wang2025layered} and VTracer~\cite{vtracer} place a dark silhouette behind separate color regions.
CelVec represents linework with explicit strokes and color with filled regions, yielding a more compact initial representation.

Compared with pixel-anchored image reconstruction, text-guided optimization can drive larger semantic deformations without pixel reference.
During this optimization, the baselines' uncoupled filled paths drift apart and develop dense self-intersections.
Starting from the same CelVec initialization, optimizing strokes and fills independently can still open seams along shared contours and let local shading spill beyond its parent region.
In contrast, relationship-preserving optimization maintains the full links encoded by CLCG as the geometry changes, keeping contour strokes aligned with region boundaries, detail strokes attached, and local color regions contained.

\begin{figure}[t]
    \centering
    \includegraphics[width=\columnwidth]{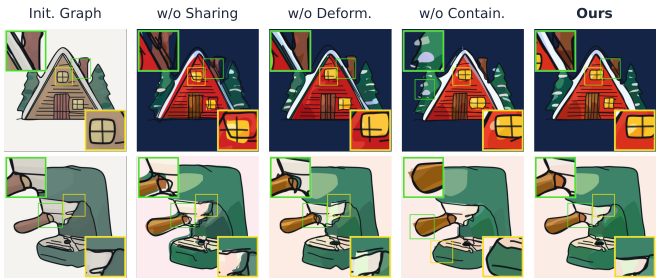}
    \caption{\textbf{Ablation of the Stage~II relationship-preserving optimization modules.} 
    }
    \label{fig:ablation_coupling}
    \vspace{-7pt}
\end{figure}

\noindent\textbf{Relationship-Preserving Optimization Modules.}
In \Cref{fig:ablation_coupling}, all variants start from the same initialized graph $\mathcal{G}_{\mathrm{init}}$.
Each ablation disables one relationship-preserving module and keeps the other two enabled.
Disabling coupled updates on shared contours (\emph{w/o Sharing}, $\mathcal{E}_{\mathrm{share}}$) lets contour strokes drift away from region boundaries, opening seams along the cabin chimney and window frame and around the portafilter handle.
Disabling coherent stroke deformation (\emph{w/o Deform.}, $\mathcal{E}_{\mathrm{bind}}$) causes detail strokes such as window mullions to detach from deformed contours.
Disabling differentiable region containment (\emph{w/o Contain.}, $\mathcal{E}_{\mathrm{contain}}$) lets local fills, including snow patches, window highlights, and shading around the handle and base, spill across their parent region boundaries.
With all three modules enabled, contour strokes stay aligned with region boundaries, detail strokes remain attached, and local fills stay within the within their parent regions throughout optimization.

\section{Conclusion}
\label{sec:conclusion}

We propose CelVec, a structure-aware method for cel-style illustration generation from text or images that integrates explicit stroke--region coupling into the vector domain.
Built on the Coupled Line--Color Graph (CLCG), CelVec decouples underlying curve geometry from appearance attributes, coupling shared contours, bound detail strokes, and contained local regions within a unified vector representation.
We further design a coarse-to-fine graph construction strategy from unified stroke and color cues that serves as an effective initialization for relationship-preserving differentiable optimization.
Extensive experiments demonstrate that our method achieves superior visual fidelity, cleaner and more compact stroke--region organization, and stronger editability compared with existing approaches.

\clearpage
\section*{LLM Usage Statement}

Gemini and ChatGPT were used as assistive tools for code implementation and debugging, and for revising and refining the manuscript.
The research ideas, methodological design, and primary manuscript content were developed by the authors.
The authors reviewed all AI-assisted contributions and take responsibility for the final manuscript, code, and results.
{
    \small
    \bibliographystyle{ieeenat_fullname}
    \bibliography{main}
}


\end{document}